\documentclass[aps,prd,10pt,twocolumn,preprintnumbers,superscriptaddress,bibnotes,nofootinbib,letterpaper,longbibliography]{revtex4-2}
             
\usepackage[english]{babel}              
\usepackage{amsmath, mathtools}
\usepackage[normalem]{ulem}  
\usepackage{graphicx}                         
\usepackage{hyperref}
\usepackage{lettrine}
\usepackage[dvipsnames]{xcolor}

\input Zallman.fd

\hypersetup{
     colorlinks   = true,
     citecolor    = darkviolet,
     urlcolor     = darkviolet,
     linkcolor    = darkviolet
}

\definecolor{darkblue}{rgb}{0.0,0.0,0.75}
\definecolor{darkred}{rgb}{0.6,0.0,0}
\definecolor{darkgreen}{rgb}{0.0,0.6,0.}
\definecolor{darkviolet}{rgb}{0.58, 0.0, 0.83}

\newcommand\redsout{\bgroup\markoverwith{\textcolor{red}{\rule[0.5ex]{2pt}{0.4pt}}}\ULon}

\newcommand{\orcid}[1]{\begingroup
  \hypersetup{hidelinks}\href{https://orcid.org/#1}{\includegraphics[width=10pt]{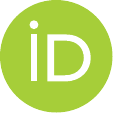}\,} \endgroup}

\begin{document}

%\preprint{SLAC-PUB-xxxxx}

\title{New Probe of Dark Matter-Nucleon Scattering with the Xenon Dark-Electron Rate}

\author{Lillian Santos-Olmsted \orcid{0000-0002-8763-3702}}
\thanks{\href{mailto:solmsted@stanford.edu}{solmsted@stanford.edu}}
\affiliation{Particle Theory Group, SLAC National Accelerator Laboratory, Stanford, CA 94305, USA}
\affiliation{Kavli Institute for Particle Astrophysics and Cosmology, Stanford University, Stanford, CA 94305, USA}

\author{Rebecca~K.~Leane \orcid{0000-0002-1287-8780}}
\thanks{\href{mailto:rleane@stanford.edu}{rleane@stanford.edu}}
\affiliation{Particle Theory Group, SLAC National Accelerator Laboratory, Stanford, CA 94305, USA}
\affiliation{Kavli Institute for Particle Astrophysics and Cosmology, Stanford University, Stanford, CA 94305, USA}

\author{Carlos Blanco \orcid{0000-0001-8971-834X}}
\thanks{\href{mailto:carlosblanco@psu.edu}{carlosblanco@psu.edu}}
\affiliation{Institute for Gravitation and the Cosmos, The Pennsylvania State University, University Park, PA 16802, USA}
\affiliation{Department of Physics, Princeton University, Princeton, NJ 08544, USA}
\affiliation{Stockholm University and The Oskar Klein Centre for Cosmoparticle Physics, Alba Nova, 10691 Stockholm, Sweden}

\author{John F. Beacom \orcid{0000-0002-0005-2631}}
\thanks{\href{mailto:beacom.7@osu.edu}{beacom.7@osu.edu}}
\affiliation{Center for Cosmology and AstroParticle Physics (CCAPP),
Ohio State University, Columbus, Ohio 43210, USA}
\affiliation{Department of Physics, Ohio State University, Columbus, Ohio 43210, USA}
\affiliation{Department of Astronomy, Ohio State University, Columbus, Ohio 43210, USA}

\date{\today}

\begin{abstract}
Dual-phase xenon experiments set the strongest limits on dark matter (DM)-nucleon scattering above a few GeV, but lose most of their sensitivity for sub-GeV masses, whose nuclear recoils fall below the keV-scale reconstruction threshold. We show that some of this reach can be recovered with data that experiments with continuous recording already have. The dark-electron rate, i.e., the raw electron hit rate, is usually discarded or heavily cut as background, but it can be used to perform an annual modulation search with the Migdal effect. This lowers the threshold to a single electron while retaining most of the exposure. We use this strategy to estimate the sensitivity of PandaX-4T, XENONnT, LZ, PandaX-xT, and XLZD. At the current measured dark-electron rate, a one-year exposure of an LZ-sized detector with continuous recording could reach the strongest existing limits for DM masses of tens of MeV for a heavy mediator. With an order-of-magnitude reduction in this rate, XLZD could improve on all current direct detection limits by at least an order of magnitude over a broad range of MeV-scale masses. Our work motivates new analyses that can be performed now with existing data, at no extra cost. 
\end{abstract}

\maketitle

%%%%%%%%%%%%%%%%%%%%%%%%%%%%%%%%%%%%%%%%%%%%%%%%%%%%%%%%%%%%%%%%%%%%%%%%%%%%%%%%%%%%%
%%%%%%%%%%%%%%%%%%%%%%%%%%%%%%%%%%%%%%%%%%%%%%%%%%%%%%%%%%%%%%%%%%%%%%%%%%%%%%%%%%%%%

\section{Introduction}

\lettrine{I}{nteractions} between dark matter (DM) and nucleons are challenging to detect for DM masses below the GeV scale. Many prominent DM experiments that search for nuclear recoils from elastic DM-nucleus scattering lose sensitivity to DM with lower masses, due to insufficient energy deposition relative to the detection threshold. One promising avenue for overcoming this issue is the Migdal effect~\cite{Migdal1941}, which is the excitation or ionization of the target induced by a nuclear recoil. In recent years, the Migdal effect has been explored extensively in the context of sub-GeV DM searches~\cite{XENON:2019zpr, DarkSide:2022dhx, PandaX:2023xgl, DAMIC-M:2025luv, Ibe:2017yqa,Dolan:2017xbu, Essig:2019xkx, Berghaus:2022pbu, Knapen:2020aky, Berghaus:2026kmj, Al-Adulrazzaq:2026xyj, Blanco:2022pkt, Blanco:2023bgz, Bell:2021ihi, Bell:2023uvf, Baxter:2019pnz, Dey:2020sai, Liang:2020ryg, MIGDAL:2022yip, Cox:2022ekg, Kahn:2024nyv, Scopel:2026aqk}. This approach offers two key benefits: efficient energy transfer from DM to electrons and greater detectability of electron signals compared to nuclear recoil signals at low energies. These two features make it possible to detect DM-nucleon interactions even when the nuclear recoil energy is below the threshold for event reconstruction. 

In present dual-phase xenon time projection chambers (TPCs) --- LUX-ZEPLIN (LZ)~\cite{LZ:2019sgr, LZ:2022lsv, LUX-ZEPLIN:2025uaf}, XENONnT~\cite{XENON:2022ltv, XENON:2024wpa, XENON:2024znc}, and PandaX-4T~\cite{PandaX-4T:2021bab, PandaX:2022xqx, PandaX:2024med} --- the dominant signal of the Migdal effect comes from ionization electrons. This is typically referred to as an S2 signal, while the rapid scintillation signal (S1) comes from the photons produced by the energy deposition of the interaction. When the deposited energy is very small, the experiment may not be able to detect an S1 signal, but an S2 signal from Migdal ionization may still be detectable due to the large electroluminescence gain of electrons extracted into the gas region of the detector. In dual-phase xenon TPCs, S2-only searches have been used to set stringent limits on DM-nucleon scattering for sub-GeV DM using the Migdal effect~\cite{XENON:2019zpr, PandaX:2023xgl}. This was also done for DarkSide-50~\cite{DarkSide:2022dhx}, an argon TPC.

%%%%%%%%%%%%%%%%%%%%%%%%%%%%%%%%%%%%%%%%%%%%%%
\begin{figure*}[t!]
    \centering
    \includegraphics[width=0.96\textwidth]{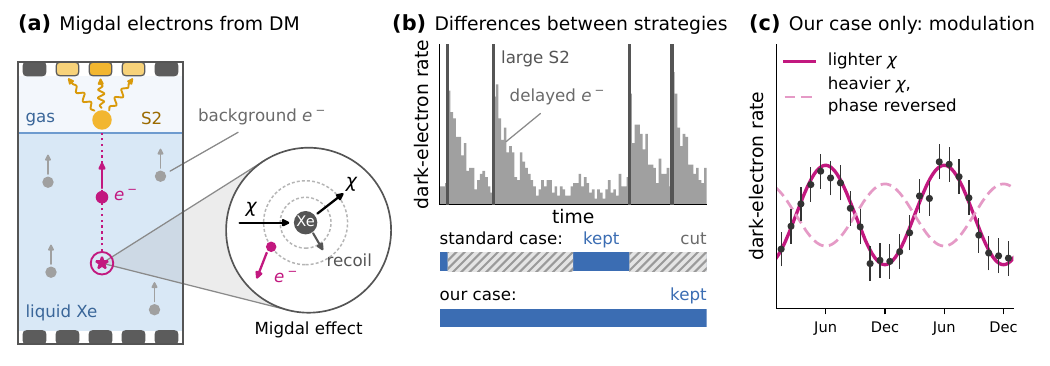}
    \caption{Schematic of our strategy contrasted with the standard one. (a) In both cases, DM-nucleus scattering ionizes a xenon atom via the Migdal effect, with the electron drifting up to produce an S2 signal among many background single electrons. (b) In the standard case, aggressive cuts to suppress delayed electrons after large S2 signals remove most of the exposure. In our case, we keep the bulk of the dark-electron rate. (c) In our case only, we enhance sensitivity by exploiting the annual modulation of the DM signal relative to the dark-electron rate. Depending on the mediator and DM mass, the phase can be reversed (dashed).}
    \label{fig:strategy}
\end{figure*}
%%%%%%%%%%%%%%%%%%%%%%%%%%%%%%%%%%%%%%%%%%%%%%

In a previous paper on DM-electron scattering~\cite{Santos-Olmsted:2026ayg}, we showed that ionization-only analyses can achieve stronger sensitivity at low DM masses by using the dark-electron rate to perform an annual modulation search. This strategy exploits the benefits of the single-electron regime, where $\mathcal{O}$(10)--MeV DM is expected to produce most of its signal, and the threshold is reduced to the ionization energy of xenon ($\sim$$10$~eV)~\cite{Essig:2011nj, Essig:2012yx, XENON:2021qze}. However, due to large single-electron backgrounds observed in xenon TPCs, these experiments either do not perform searches in this regime or apply severe exposure cuts to reduce backgrounds. We showed that instead it is advantageous to retain 
most of the exposure in the dark-electron rate and perform an annual modulation search. Our strategy does not include any event-level classification, which makes it qualitatively different from other annual modulation searches conducted or proposed with xenon data~\cite{XENON100:2015hgt, XENON:2017nik, LUX:2018xvj, XMASS:2018koa, Essig:2017kqs}. 

In this paper, we use our dark-electron rate strategy to instead test DM-nucleon scattering. We estimate the potential sensitivity of xenon TPCs to annual modulation signals produced by the DM-induced Migdal effect (Fig.~\ref{fig:strategy}). While the strategy described in Ref.~\cite{Santos-Olmsted:2026ayg} focused on DM-electron interactions, it is also directly applicable to DM-nucleon scattering because Migdal ionization can lead to the detection of individual electrons in the same manner as with DM-electron scattering. To our knowledge, an annual modulation analysis of the dark-electron rate has not been proposed nor used to probe DM-nucleon scattering in direct detection experiments. 

We emphasize that now is an ideal time to perform an analysis with dark-electron rates because triggerless data acquisition (DAQ) systems, like those used in XENONnT and PandaX-4T, continuously record the dark-electron rate throughout essentially the entire runtime of the detector~\cite{XENON:2022vye, Yang:2021hnn}. This analysis can also be done for LZ with its triggered DAQ system by using the dark-electron rates recorded within its trigger windows, although the exposure would be smaller~\cite{LZ:2022lsv, LZ:2024bvw, LUX-ZEPLIN:2025uaf}. Therefore, our proposed analysis can be performed in existing detectors right now at no extra cost, and can be likewise adopted by next generation direct detection experiments.

In the following, we calculate the DM signal rate and then the expected sensitivity. Finally, we conclude and outline recommended next steps.

%%%%%%%%%%%%%%%%%%%%%%%%%%%%%%%%%%%%%%%%%%%%%%%%%%%%%%%%%%%%%%%%%%%%%%%%%%%%%%%%%%%%%%%%%

%%%%%%%%%%%%%%%%%%%%%%%%%%%%%%%%%%%%%%%%%%%%%%
\begin{table*}[t]
\centering
\small
\setlength{\tabcolsep}{11pt}
\begin{tabular}{lccccc l}
\hline\hline
 & $M_{\rm act}$ [metric ton] & Live time [\%] & $P_I$ [\%] & $P_E$ [\%] & $\xi$ & References \\
\hline
LZ & 7.0 & $\sim5$ & 91--97 & 72--98 & 0.57--0.95 &
\cite{Mount:2017qzi, LZ:2019sgr, LZ:2024zvo, LUX-ZEPLIN:2025uaf, LZ:2022lsv, LZ:2024bvw} \\

XENONnT & 5.9 & $ \gtrsim 99$ & 81--95 & 50--56 & 0.35--0.53 &
\cite{XENON:2024mlv,XENON:2024kbh,Kopec:2023uii,XENON:2022ltv,XENON:2024wpa,XENON:2024znc, XENON:2022vye} \\

PandaX-4T & 3.7 & $ \gtrsim 99$ & 53--80 & 85--98 & 0.39--0.78 &
\cite{PandaX-4T:2021bab, PandaX:2024med, Yang:2021hnn, PandaX:2024cic, He:2021sbc} \\

PandaX-xT & 43 & $ \gtrsim 99$ & 53--80 & 85--98 & 0.39--0.78 & 
\cite{PandaX-4T:2021bab, PandaX:2024med, Guo:2026frk, PANDA-X:2024dlo} \\

XLZD & 60 & $ \gtrsim 99$ & 81--97 & 85--98 & 0.60--0.95 & 
\cite{XLZD:2024nsu, XLZD2025ESPPU} \\
\hline\hline
\end{tabular}
\caption{Detector parameters and resulting detection efficiency, $\xi$, using $P_R \simeq 87$--$100\%$~\cite{Santos-Olmsted:2026ayg, XENON:2019izt, Szydagis:2011tk, XENON:2021qze, Szydagis:2022ikv}. Values are the same as Ref.~\cite{Santos-Olmsted:2026ayg}. For PandaX-xT, we use the PandaX-4T efficiency values.}
\label{tab:efficiency}
\end{table*}
%%%%%%%%%%%%%%%%%%%%%%%%%%%%%%%%%%%%%%%%%%%%%%

%%%%%%%%%%%%%%%%%%%%%%%%%%%%%%%%%%%%%%%%%%%%%%%%%%%%%%%%%%%%%%%%%%%%%%%%%%%%%%%%%%%%%%%%%

\section{Dark Matter Signal Rate Calculation}
\label{sec:sigRate}

The observable is the rate of detected electrons from DM-induced Migdal ionization,  
\begin{equation}
R = R_{\text{prim}} + R_{\text{sec}},
\end{equation}
where $R_{\text{prim}}$ is the rate of primary electrons detected from the original ionization event and $R_{\text{sec}}$ is the rate of secondary electrons detected from the ionization of other atoms~\cite{Essig:2012yx, Essig:2017kqs}. $R_{\text{prim}}$ is
\begin{equation}
    R_{\text{prim}} = \int \xi \frac{dR}{dE_{er}} dE_{er}, 
\end{equation}
where ${dR}/{dE_{er}}$ is the differential ionization rate of the DM-induced Migdal effect, and $\xi$ is the detector's efficiency factor. Following the calculations of Refs.~\cite{Ibe:2017yqa, Essig:2019xkx}, the differential ionization rate per unit target mass as a function of the electron's energy after ionization $E_{er}$ is 
\begin{align}
\label{eq:diffRate}
    &\frac{dR}{dE_{er}} = \frac12 \frac{\rho_{\chi}}{m_{\chi}} A^2 \frac{\bar{\sigma}_n}{\mu_n^2} \\ &\times \sum_{n,\ell} \int dE_R \ |F_{N}(E_R)|^2 \ |F_{\text{DM}}(q_N)|^2 \ \eta(v_{\text{min}}) \ \frac{1}{2\pi} \frac{dp_{n, \ell}}{dE_{er}},\nonumber
\end{align}
where $\rho_{\chi} = 0.4 \ \text{GeV}/\text{cm}^3$ is the local DM density, $m_{\chi}$ is the DM mass, $A$ is the nuclear mass number, $\bar{\sigma}_n$ is the DM-nucleon cross section, and $\mu_n$ is the DM-nucleon reduced mass. The integral over the nuclear recoil energy, $E_R$, includes the nuclear form factor, $F_{N}(E_R)$; the DM form factor, $F_{\text{DM}}(q_N)$; the mean inverse DM velocity, $\eta(v_{\text{min}})$; and the differential ionization probability via the Migdal effect, $dp_{n, \ell}/dE_{er}$. 

For the nuclear form factor, we use the Helm form factor $|F_N(E_R)|^2 = e^{-E_R/E_N}$, with $E_N = 3/(2m_N \Lambda_N^2)$ being the energy scale that defines loss of coherence in the nucleus, as a function of the nuclear mass $m_N$ and the nuclear radius $\Lambda_N = (0.91(m_N/\text{GeV})^{1/3} +0.3) \ \text{fm}$~\cite{Busoni:2017mhe, Helm:1956zz}. The DM form factor $F_{\text{DM}}(q_N)$ captures the dependence of the DM-nucleus scattering amplitude on the momentum transferred to the nucleus $q_N = \sqrt{2m_NE_R}$, 
\begin{equation}
    |F_{\text{DM}}(q_N)|^2 = \frac{\overline{|\mathcal{M}_n(q_N)|^2}}{\overline{|\mathcal{M}_n(q_0)|^2}},
\end{equation}
where $\mathcal{M}_n(q_N)$ is the matrix element of DM scattering off a free nucleon and $q_0$ is a reference momentum. For a heavy mediator, $|F_{\text{DM}}(q_N)|^2$ reduces to $1$. For a light mediator, $|F_{\text{DM}}(q_N)|^2 = q_0^4/q_N^4$. The DM-nucleon cross section $\bar{\sigma}_n$ is evaluated at $q_0$, 
\begin{equation}
    \bar{\sigma}_n = \frac{\mu_n^2 \overline{|\mathcal{M}_n(q_0)|^2}}{16 \pi m_{\chi}^2 m_n^2},
\end{equation}
where $m_n$ is the nucleon mass and $q_0=m_{\chi}v_0$ is the typical DM momentum~\cite{Berghaus:2022pbu}, with $v_0$ given below. Note that Eq.~(\ref{eq:diffRate}) assumes equal couplings to protons and neutrons. 

To obtain the differential ionization probability, $dp_{n, \ell}/dE_{er}$, we use data from Ref.~\cite{Ibe:2017yqa} for xenon, which are also used in the XENON1T and PandaX-4T Migdal analyses~\cite{XENON:2019zpr, PandaX:2023xgl}. These probabilities are normalized to $q_e = m_e \times 10^{-3}$, where $q_e \simeq (m_e/m_N) q_N$ is the momentum transferred to the electron. The dependence of $dp_{n, \ell}/dE_{er}$ on $E_R$ then comes from rescaling it by $q_e^2/(m_e \times10^{-3})^2$. The ionization probabilities depend on the atomic calculation used, particularly near threshold. For the xenon 5p orbital, the probabilities of Ref.~\cite{Cox:2022ekg} are about a factor of $\sim$2 smaller than those of Ref.~\cite{Ibe:2017yqa} at electron energies of a few eV, which Ref.~\cite{Cox:2022ekg} attributes to the treatment of exchange and to the different orbital binding energies of the two calculations. In addition, the probabilities in Ref.~\cite{Ibe:2017yqa} are computed for isolated atoms. Because the electronic structure of liquid xenon relevant for DM-induced ionization is similar to that of the isolated atom, with differences in the DM-electron ionization rate only for DM masses below $6$~MeV~\cite{Catena:2025ung}, we expect the isolated-atom probabilities to be a good approximation in the liquid. 

The mean inverse velocity of the DM is 
\begin{equation}
    \eta(v_{\text{min}}) = \int{d^3v \ g_\chi(\vec{v})\frac{1}{v}\Theta(v-v_{\text{min}})},
\end{equation}
where we assume a spherically symmetric Maxwell-Boltzmann distribution for the DM velocity distribution $g_\chi(\vec{v})$, with local mean velocity $v_0 = 230 \ \text{km/s}$, galactic escape velocity $v_{\text{esc}}=600 \ \text{km/s}$, and Earth's velocity in the Milky Way rest frame $v_E = 240 \ \text{km/s}$~\cite{Essig:2015cda}. The minimum DM velocity $v_{\text{min}}$ required to achieve an energy transfer of $E_{er} + |E_b^{n,\ell}|$ to the electron is 
\begin{equation}
\label{Eq:vmin}
    v_{\text{min}} = \frac{m_NE_R + \mu_N(E_{er}+|E_b^{n,\ell}|)}{\mu_N\sqrt{2m_NE_R}},
\end{equation}
where $\mu_N$ is the DM-nucleus reduced mass and $E_b^{n,\ell}$ is the binding energy of the orbital with quantum numbers $n$ and $\ell$. For $E_b^{n,\ell}$, we use the xenon binding energies tabulated in  Ref.~\cite{Bunge:1993jsz}. Equation~(\ref{Eq:vmin}) can be used to find the minimum and maximum values of $E_R$ by setting $v_{\text{min}} = v_{\text{esc}} + v_E$, the maximum kinematically allowed DM velocity. Similarly, the upper bound on the energy transferred to the electron can be found as $E_{er} + |E_b^{n,\ell}|< \frac12 \mu_{N}(v_{\text{esc}}+v_E)^2$. For the $5p$ orbital, this corresponds to a minimum DM mass of $\simeq 3$~MeV. 

We also need to account for the overall survival probability of the ionized electron as it travels through the detector. This is encapsulated by the efficiency factor $\xi$, which is~\cite{Santos-Olmsted:2026ayg} 
\begin{equation}
    \xi = P_R \times P_I \times P_E,
\end{equation}
where $P_R$ is the recombination survival probability, $P_I$ is the impurity survival probability, and $P_E$ is the extraction efficiency of the electron into the gaseous phase. For each of these probabilities, we use the values in Table~\ref{tab:efficiency}, taken from Ref.~\cite{Santos-Olmsted:2026ayg}. 

The detection rate of secondary electrons $R_{\text{sec}}$ depends on the production rate of primary electrons and the probability of detecting a number $n_{\text{sec}}$ of secondary electrons per primary electron. Following Ref.~\cite{Essig:2017kqs}, $n_{\text{sec}} = n^{(1)} + n^{(2)}$, where $n^{(1)}$ is the number of electrons directly ionized by the primary electron and $n^{(2)}$ is the number of electrons ionized by de-excitation photons created when inner-shell primary electrons are ionized. We set $n^{(1)} = \text{Floor}(E_{er}/W)$ and $n^{(2)} = (0, 0, 4, 6, 3)$ for orbitals ($5p$, $5s$, $4d$, $4p$, $4s$), where $W = 13.7 \pm 0.2$~eV is the energy needed to produce a photon or electron in liquid xenon~\cite{XENON:2019izt}. The probability that a primary electron or de-excitation photon will produce an electron that survives recombination is~\cite{XENON:2021qze}
\begin{equation}
    p_e = (1 - \langle r \rangle)/(1+\langle N_{\text{ex}}/N_{\text{ion}}\rangle)\,,
\end{equation}
where $\langle r \rangle$ is the average recombination fraction, which is absorbed as $P_R = 1 - \langle r \rangle$ in $\xi$~\cite{Santos-Olmsted:2026ayg}, and $\langle N_{\text{ex}}/N_{\text{ion}}\rangle \simeq 0.06$--$0.2$~\cite{Szydagis:2011tk, Szydagis:2022ikv} is the exciton-to-ion ratio. Considering that the average number of secondary electrons produced per primary electron is $p_e n_{\text{sec}}$, secondary electrons are detected at a rate 
\begin{align}
\label{eq:Rsec}
    &R_{\text{sec}} = \xi \int dE_{er} \frac12 \frac{\rho_{\chi}}{m_{\chi}} A^2 \frac{\bar{\sigma}_n}{\mu_n^2} \sum_{n,\ell} \frac{n^{(1)}+n^{(2)}}{1+\langle N_{\text{ex}}/N_{\text{ion}}\rangle}  \\ &\times  \int dE_R \ |F_{N}(E_R)|^2 \ |F_{\text{DM}}(q_N)|^2 \ \eta(v_{\text{min}})\ \frac{1}{2\pi} \frac{dp_{n, \ell}}{dE_{er}}.\nonumber
\end{align}
We set $\langle N_{\text{ex}}/N_{\text{ion}}\rangle = 0.13$ where it appears explicitly in Eq.~(\ref{eq:Rsec}), but the full range of $\langle N_{\text{ex}}/N_{\text{ion}}\rangle$ is incorporated in the range of $\xi$ shown in Table~\ref{tab:efficiency}.

%%%%%%%%%%%%%%%%%%%%%%%%%%%%%%%%%%%%%%%%%%%%%%%%%%%%%%%%%%%%%%%%%%%%%%%%%%%%%%%%%%%%%%%%%
%%%%%%%%%%%%%%%%%%%%%%%%%%%%%%%%%%%%%%%%%%%%%%%%%%%%%%%%%%%%%%%%%%%%%%%%%%%%%%%%%%%%%%%%%

\section{Dark Matter Sensitivity}
\label{sec:sensitivity}

%%%%%%%%%%%%%%%%%%%%%%%%%%%%%%%%%%%%%%%%%%%%%%
\begin{figure*}[t]
    \centering
    \includegraphics[width=\textwidth]{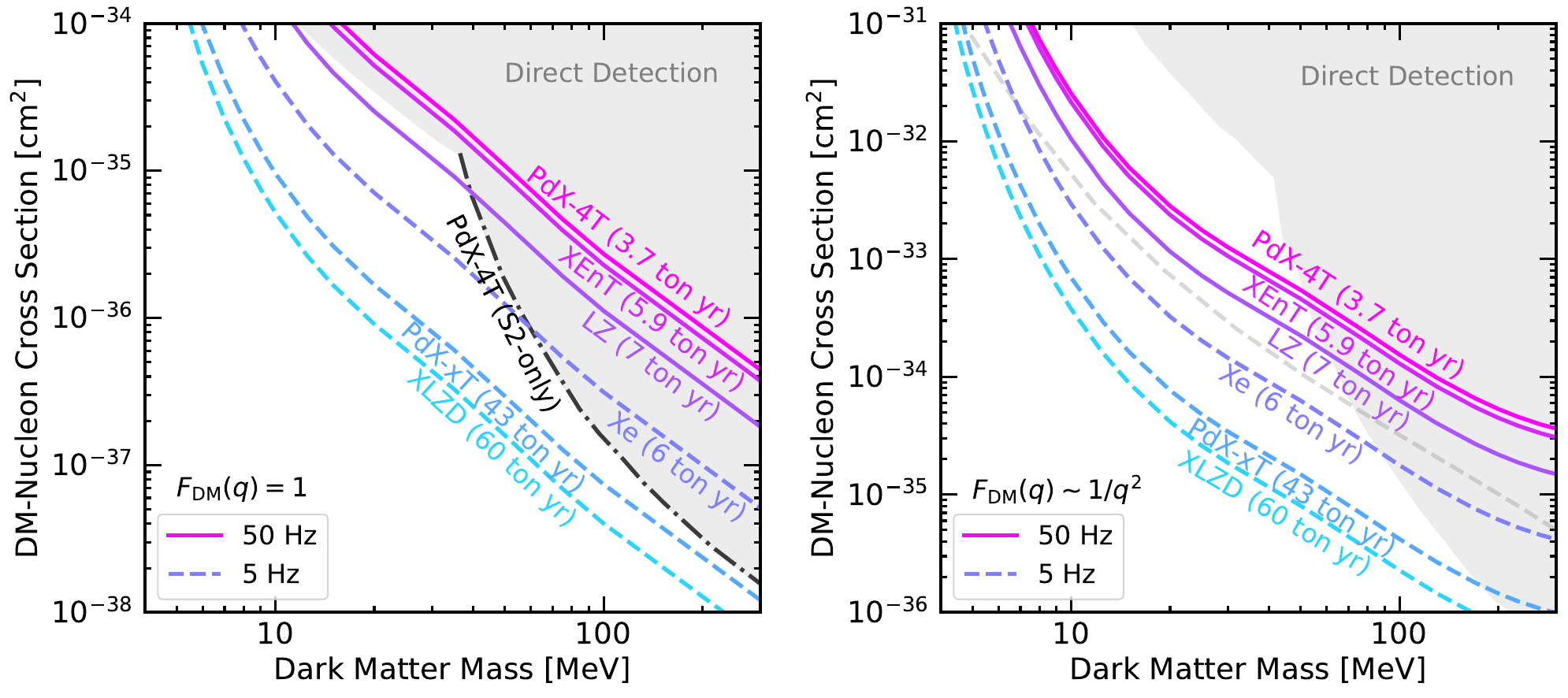}
    \caption{Projected 95\% C.L. sensitivity to DM-nucleon scattering cross sections using the dark-electron rate with annual modulation in current and planned dual-phase xenon experiments for a heavy mediator (left panel) and a light mediator (right panel), assuming 100\% live time (see text). PdX and XEnT denote PandaX and XENONnT. The solid lines assume the current measured dark-electron rate of $50$~Hz after minimal cuts~\cite{LZ_WS2025_LowMassWIMP}, while the dashed lines correspond to an optimistic benchmark dark-electron rate of $5$~Hz. Current direct detection limits from the Migdal effect are indicated by the gray shaded region~\cite{DAMIC-M:2025luv, PandaX:2023xgl, Essig:2019xkx, XENON10:2011prx, XENON:2019gfn} and the gray dashed line (see public data of Ref.~\cite{DAMIC-M:2025luv}). The black dot-dashed line outlines the PandaX-4T S2-only constraints~\cite{PandaX:2023xgl}. Each curve uses the mean detection efficiency of Table~\ref{tab:efficiency}, and the 6--ton curve uses $\xi = 1$.}
    \label{fig:sensitivity}
\end{figure*}
%%%%%%%%%%%%%%%%%%%%%%%%%%%%%%%%%%%%%%%%%%%%%%

We adapt the procedure of Ref.~\cite{Santos-Olmsted:2026ayg} to calculate the sensitivity of xenon experiments to DM-nucleon scattering from Migdal ionization. The signal can be extracted from the background using the annual modulation of the DM wind relative to Earth. The approximate modulation fraction $f_{\text{mod}}$ is 
\begin{equation}
    f_{\text{mod}} = \frac{R_{\text{high}}-R_{\text{low}}}{2 R_0},
\end{equation}
where $R_{\text{high}}$ ($R_{\text{low}}$) is the Migdal ionization rate when $15$~km/s is added to (subtracted from) $v_E$, and $R_0$ is the rate calculated using the standard value of $v_E$. To set the $95\%$ confidence level (C.L.) sensitivity, we impose $S = 2\sqrt{B}/|f_{\text{mod}}|$, where $S$ and $B$ are the signal and background counts over the exposure time. This relation assumes a statistics-limited regime where the background rate is the time-averaged dark-electron rate of a particular experiment, which is sufficient for a theoretical sensitivity estimate. However, in real experiments, this scaling may not hold depending on detector systematics and the nature of modulating backgrounds in phase with the DM signal. See Refs.~\cite{Leane:2025efj, Santos-Olmsted:2026ayg} for detailed discussions on the feasibility of extracting a DM signal considering multiple backgrounds, including those with annual modulations.

Note that it is possible for $f_{\text{mod}}$ to be negative, which constitutes a phase reversal. One might expect that $R_{\text{high}}$ would always be larger than $R_{\text{low}}$, but for certain parameters this is not the case. Although faster DM ionizes electrons more often, these additional ionization events are pushed to large momentum transfer, where they are suppressed by the nuclear form factor for a heavy mediator or by the $1/q^4$ dependence for a light mediator. The increased speed in June therefore favors fast, inefficiently ionizing DM over slow, efficiently ionizing DM, so the rate may not peak in June. As discussed in Ref.~\cite{Freese:2012xd}, for the standard halo model there is a phase reversal at low recoil energies, corresponding to low $v_{\text{min}}$. In terms of DM mass, low $v_{\text{min}}$ can only be reached by larger DM masses. Indeed, we find that $f_{\text{mod}}$ is negative for $m_{\chi}$ greater than $\sim$$100$~GeV in the heavy mediator case and $m_{\chi}$ greater than $\sim$$600$~MeV in the light mediator case. Therefore, the sign of the observed $f_{\text{mod}}$ could be used to determine whether the DM mass is above or below the expected mass where the phase reversal occurs. This expected mass is lower for the light mediator because the DM form factor suppression ($1/q^4$) at the relevant momentum transfers is stronger than the nuclear form factor suppression. 

Figure~\ref{fig:sensitivity} shows the potential sensitivity to DM-nucleon scattering using dark-electron rates with annual modulation in LZ, XENONnT, PandaX-4T, PandaX-xT, and XLZD. These sensitivities assume a runtime of one year and the full active target mass of each detector. For the current detectors --- LZ, XENONnT, and PandaX-4T --- we assume the dark-electron rate measured by LZ, which is $\sim$$50$~Hz~\cite{LZ_WS2025_LowMassWIMP}. This rate assumes a live time cut of $\sim$$10\%$, but we consider a live time of 100\% in our sensitivity estimates for all detectors. Although XENONnT also has published dark-electron rates~\cite{Peres:2023rdv, Riya:2025eze, XENON:2024znc}, these are either completely uncut or cut so heavily that the exposure is reduced by a factor of $\sim$$10^4$. Because there is no analogous dark-electron rate with minimal cuts published for XENONnT and PandaX-4T, we use the same dark-electron rate for all three detectors for uniformity and comparison.

Figure~\ref{fig:sensitivity} also shows potential sensitivities assuming that the dark-electron rate can be reduced by an order of magnitude ($5$~Hz) in the future. We use this dark-electron rate for the sensitivities of a $6$--ton xenon detector corresponding to the approximate target mass of current xenon TPCs, as well as upcoming detectors PandaX-xT and XLZD. To achieve a dark-electron rate of $5$~Hz, a better understanding of single-electron backgrounds would be required. The primary source of single-electron backgrounds in xenon TPCs is expected to be delayed electron emission from larger S2 signals, which occurs when electrons are trapped by impurities in the detector and released at a later time~\cite{XENON:2021qze, XENON:2024znc, LUX-ZEPLIN:2025uaf}. However, the impurity species responsible for this trapping is unknown, and the release mechanism is also not well understood. Some hypotheses exist regarding the release mechanism and its dependence on the drift field of the detector, but further investigation is needed~\cite{LUX-ZEPLIN:2025uaf}. With dedicated studies aiming to identify the exact sources of trapping and release of delayed electrons, it will likely be possible to significantly reduce the dark-electron rate.

While the live time for XENONnT and PandaX-4T is effectively 100\% due to their triggerless DAQ, LZ has a live time of 5\% because it only records the dark-electron rate within its trigger windows~\cite{LZ:2022lsv, LZ:2024bvw, LUX-ZEPLIN:2025uaf}. Because our sensitivity scales as the inverse square root of the exposure, this reduced live time would weaken the LZ projection in Fig.~\ref{fig:sensitivity} by a factor of $\sqrt{20} \simeq 4.5$. This loss is larger than the factor of $\sqrt{10} \simeq 3$ gained by reducing the dark-electron rate from 50~Hz to 5~Hz, so for a triggered detector, recording continuously can matter even more than lowering the background. Therefore, the results we show here strongly motivate a triggerless DAQ so that the full runtime of the detector can be used as exposure. The plan for PandaX-xT and XLZD is to scale up the DAQ systems of current detectors~\cite{He:2021sbc, Guo:2026frk, XLZD:2024nsu}, and our projections for these detectors assume that continuous recording is kept.

For comparison, we also show current direct detection limits from the Migdal effect in DAMIC-M~\cite{DAMIC-M:2025luv}, PandaX-4T~\cite{PandaX:2023xgl}, XENON10~\cite{Essig:2019xkx, XENON10:2011prx}, and XENON1T~\cite{Essig:2019xkx, XENON:2019gfn}. For the heavy mediator, the black dot-dashed line corresponds to the PandaX-4T S2-only constraints from 2023, while the remaining limits are from DAMIC-M. For the light mediator, the constraints shown in the gray shaded region are from S2-only analyses in XENON10 and XENON1T, and the gray dashed line corresponds to limits from DAMIC-M (this limit is not shown in Ref.~\cite{DAMIC-M:2025luv} but it is provided in its unpublished public data release). The XENON10 and XENON1T limits of Ref.~\cite{Essig:2019xkx} are defined at a reference momentum $q_0 = \alpha m_e$, and we rescale them to $q_0 = m_\chi v_0$. Relative to the xenon constraints~\cite{Essig:2019xkx}, our estimated sensitivities for all detectors reach smaller cross sections at DM masses below a few tens of MeV. Future detectors can improve sensitivity  compared to all current direct detection constraints for DM masses from about $5$~MeV to about $100$~MeV, assuming the optimistic benchmark dark-electron rate of $5$~Hz. 

%%%%%%%%%%%%%%%%%%%%%%%%%%%%%%%%%%%%%%%%%%%%%%%%%%%%%%%%%%%%%%%%%%%%%%%%%%%%%%%%%%%%%
%%%%%%%%%%%%%%%%%%%%%%%%%%%%%%%%%%%%%%%%%%%%%%%%%%%%%%%%%%%%%%%%%%%%%%%%%%%%%%%%%%%%%

\section{Conclusions and Outlook}
\label{sec:conc}

We show that the sensitivity to DM-nucleon scattering via the Migdal effect can be improved at low DM masses by using the dark-electron rate to search for an annual modulation signal in xenon experiments. This method exploits the low threshold of the single-electron regime, which is largely ignored in many xenon experiments due to large backgrounds. In searches that do consider single-electron rates, stringent exposure cuts are applied to minimize the background. By instead using the bulk of the dark-electron rate and retaining most of the exposure in an annual modulation search, it is possible to achieve better sensitivity at low DM masses in xenon TPCs, despite the larger background in the single-electron regime. Using this strategy, we show the potential DM-nucleon scattering sensitivities of XENONnT, LZ, PandaX-4T, PandaX-xT, and XLZD, assuming the measured dark-electron rate and also an optimistic benchmark. 

With the current setup of xenon TPCs, using the dark-electron rate can enable them to extend their sensitivity to a new region of parameter space that was previously inaccessible to them. These experiments could perform even better with a lower dark-electron rate, and potentially surpass current direct detection limits. This motivates better understanding the sources of single-electron backgrounds in order to mitigate them without harsh exposure cuts. With a dark-electron rate of $5$~Hz, XLZD could improve on current direct detection constraints by more than an order of magnitude for DM masses between about $6$ and $50$~MeV, and by up to a factor of $\sim$$40$ for a heavy mediator. All of this assumes the continuous recording of the dark-electron rate with a triggerless DAQ. Using the measured dark-electron rate, LZ could reach current direct detection limits for a heavy mediator at DM masses of $10$--$40$~MeV if they adopted a triggerless DAQ. However, LZ can still extend their sensitivity to lower masses using their triggered DAQ, though the smaller exposure would lead to weaker sensitivity. XENONnT and PandaX-4T already use triggerless DAQs, so they have the potential to reach the sensitivities we show right now. 

This strategy can be implemented at no extra cost with current or planned detectors. The various xenon TPCs we consider at different locations can cross check each other's results and form a robust search program that accounts for different detector systematics. This analysis could also be done with argon TPCs, such as the upcoming DarkSide-20k, which will have an active target mass of $\sim$$50$ metric tons and a triggerless DAQ~\cite{DarkSide-20k:2024yfq}. Studies of single-electron rates in argon detectors would be beneficial for characterizing the potential gains in sensitivity using our dark-electron rate strategy. Furthermore, it would be interesting to investigate the potential sensitivity of dual-phase TPCs using two-electron rates with minimal exposure cuts and annual modulation, as this bin would have a much lower background and still have the capability of probing lighter DM masses. Finally, a similar method to our dark-electron rate strategy can be applied considering molecular Migdal excitation with the dark rates of photomultiplier tubes in liquid-scintillator neutrino detectors~\cite{Leane:2025efj,Santos-Olmsted:2025nuk}, complementing the calculation of the Migdal ionization sensitivity in JUNO~\cite{Scopel:2026aqk}. We will explore this in future work. 

%%%%%%%%%%%%%%%%%%%%%%%%%%%%%%%%%%%%%%%%%%%%%%%%%%%%%%%%%%%%%%%%%%%%%%%%%%%%%%%%%%%%%
%%%%%%%%%%%%%%%%%%%%%%%%%%%%%%%%%%%%%%%%%%%%%%%%%%%%%%%%%%%%%%%%%%%%%%%%%%%%%%%%%%%%%

\acknowledgments

We are grateful for helpful discussions with Dan Akerib, Tomasz Biesiadzinski, Tom Shutt, Ann Wang, and the broader LZ group at SLAC. LSO and RKL are supported by the U.S.\ Department of Energy under Contract DE-AC02-76SF00515. JFB is supported by National Science Foundation Grant No.\ PHY-2609870 and acknowledges visitor support from the World Research Hub (WRH) Program of Institute of Science Tokyo. The authors used AI to assist in making Fig.~\ref{fig:strategy}. All calculations, results, and writing were developed by the authors.

%%%%%%%%%%%%%%%%%%%%%%%%%%%%%%%%%%%%%%%%%%%%%%%%%%%%%%%%%%%%%%%%%%%%%%%%%%%%%%%%%%%%%
%%%%%%%%%%%%%%%%%%%%%%%%%%%%%%%%%%%%%%%%%%%%%%%%%%%%%%%%%%%%%%%%%%%%%%%%%%%%%%%%%%%%%

\bibliographystyle{apsrev4-1}
\bibliography{main}

\end{document}